\documentclass[12pt,a4paper]{report}
\usepackage{palatino}
\usepackage[authoryear, round]{natbib}
\usepackage{bibentry}
\usepackage[colorlinks=true, citecolor=BrickRed, linkcolor=blue, urlcolor=blue]{hyperref}
\makeatletter
\renewcommand\bibentry[1]{\nocite{#1}{\frenchspacing\@nameuse{BR@r@#1\@extra@b@citeb}}}
\makeatother
\usepackage{xurl}
\usepackage[margin=2.5cm]{geometry}
\usepackage[dvipsnames]{xcolor}
\usepackage[T1]{fontenc}
\usepackage[ngerman,english]{babel}   % or [english,ngerman] for a bilingual thesis
\definecolor{customblue}{HTML}{155DFC}
\definecolor{custompink}{HTML}{C81CDE}
\definecolor{customgreen}{HTML}{008080}

\usepackage{multirow}
\usepackage{tabularx}
\usepackage{booktabs}   % optional, for nicer rules
\usepackage{array}      % for >{\raggedright\arraybackslash} in column specs
\usepackage{ragged2e}   % for \RaggedRight in cells
\usepackage{microtype}
\usepackage{rotating}
\usepackage{pdfpages}
\usepackage{graphicx}
\usepackage{tcolorbox}
\usepackage{footnote}

\begin{document}
\nobibliography*

\hypersetup{pageanchor=false}
\begin{titlepage}
    \centering
    {\raggedright\includegraphics[width=0.42\linewidth]{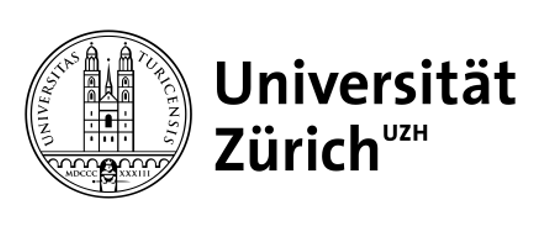}\par}
    \vspace{-0.4cm}
    {\raggedright\large\bfseries \hspace{0.2cm} Department of Informatics\par}

    \vspace{1cm}

    \rule{\linewidth}{0.8pt}\\[0.4cm]
    %Towards Efficient Intervention Policies on Social Media: Understanding Users' Behavior and Validating Generative Social Media Simulations
    {\Huge\bfseries Towards Intervention Policies on Social Media for a Better Society:\par}
    \vspace{0.3cm}
    {\large\bfseries Understanding Users' Behavior and Validating Generative Simulations\par}
    \vspace{0.3cm}
    \rule{\linewidth}{0.8pt}

    \vspace{1.5cm}
    {\normalsize Dissertation submitted to the Faculty of Business, Economics and Informatics of the University of Zurich\par} %\\[0.4cm]\textit{Doctor of Philosophy}
\vspace{1cm}
    {\normalsize to obtain the degree of Doktorin der Wissenschaften, Dr. sc. (corresponds to Doctor of Science, PhD)\par}
    \vspace{2cm}
    {\normalsize presented by:\par}
    \vspace{0.5cm}
    {\Large\bfseries Azza Bouleimen\par}
    \vspace{0.2cm}
    {\normalsize from Tunis, Tunisia\par}
    \vspace{2cm}
    {\normalsize approved in September 2026\par}
    \vfill

    {\normalsize at the request of:\\Prof. Dr. Anikó Hannák\\Prof. Dr. Jana Diesner\\Prof. Dr. Jana Lasser\\Prof. Dr. Silvia Giordano}

\end{titlepage}

% Plain page after the title page (no heading, no page number)
\thispagestyle{empty}
\vspace*{\fill}

\noindent
The Faculty of Business, Economics and Informatics of the University of Zurich hereby authorizes the printing of this dissertation, without indicating an opinion of the views expressed in the work.

\vspace{1.5cm}

\begin{flushright}
    Zurich, September 16\textsuperscript{th}, 2026

    \vspace{0.5cm}

    The Chairperson of the Doctoral Board: \\Prof. Dr. Elaine Huang
\end{flushright}

\vspace*{\fill}
\clearpage

\hypersetup{pageanchor=true}

\pagenumbering{roman}

\chapter*{Abstract}
\addcontentsline{toc}{chapter}{Abstract}
% motivation - context
Undesired behaviors in online environments such as misinformation and hate speech are a concerning widespread phenomenon, especially on social media.
In fact, these harms present serious consequences on public health, democracy and mental health, to cite a few.
This thesis acknowledges the importance of effective intervention policies implemented in online social platforms to mitigate these harms.

% gap - problem to address
A review of the current state of the art revealed the limited efficiency of most interventions and the counter-productivity of some others.
This work identified two gaps potentially behind the ineffectiveness of mitigation measures: \textit{(i)} a lack of understanding of users' behavior online, and \textit{(ii)} inadequate methods for designing intervention policies.
Specifically, for gap \textit{(i)}, the field was missing research on the way users dealt with true and false narratives when they intended to fact-check information by themselves, as well as a deeper understanding of the dynamics of toxic behavior inter- and intra-communities on social media.
When further investigating gap \textit{(ii)} instead, I identified a methodological flaw consisting of limited validation of generative social media simulations, a promising approach increasingly adopted in the field to test and tune intervention policies.

% goals
This thesis is then structured around two main goals: \textbf{(1) understanding users' behavior online}, and \textbf{(2) validating generative social media simulations}.

% contributions
When addressing \textbf{goal (1)}, my work revealed that online search helps to confirm true news but not as much to refute false ones.
This emphasizes the fact that moderation needs to happen on a platform level as users struggle to protect themselves from potential harms.
In addition, I found that, unlike the widespread belief that users radicalize through time, less toxic users leave the conversation at some point, giving the false impression that the overall toxicity level of the community is increasing.
This prompts the community to change the paradigm of designing intervention policies; moving from ``how to block problematic users'' to ``how to keep everyone in the conversation in the first place''.
When addressing \textbf{goal (2)}, I focused on two validation aspects missing in the literature: validating group conversations on social media generated by LLMs, and investigating whether the Illusory Truth Effect (ITE), a cognitive bias involved in misinformation adoption, is present in LLMs in generative social media simulations.
My results show that LLMs can be a good proxy for group conversations on social media, while they fail to systematically reproduce the ITE in simulations.
The latter result invites the community to be cautious when drawing conclusions from simulations of misinformation spread.

% conclusion
This thesis work contributes to building better intervention policies for social media, making it, hopefully, a healthy and safe space for all, while preserving society's well-being.

\chapter*{Acknowledgments}
\addcontentsline{toc}{chapter}{Acknowledgments}

I would like to express my deepest gratitude:

To Anikó, my advisor from the University of Zurich, from whom I learned much more than being a researcher, and who, in an unexpected way, gave me confidence, independence and guidance, in a time I needed it the most.

To Silvia, my advisor from the University of Applied Sciences and Arts of Southern Switzerland, who offered me a much-needed guidance through the first tough years of my thesis, and who has inspired strength in me while giving me the freedom and the support I needed later in the process.

To my PhD proposal and PhD thesis reviewers, for their constructive feedback and advice: Prof. Dr. David Garcia,  Prof. Dr. Gianluca Demartini, Prof. Dr. Jana Diesner, Prof. Dr. Jana Lasser and Prof. Dr. Lexing Xie.

To my mentors Dr. Nicolò Pagan and Dr. Aleksandra Urman, thank you both for all your advice, teaching, and for patiently answering my long and anxious inquiries about research, academia and life. 

To the Social Computing Group (Ancsa, Corinna, Desheng, Elsa, Joe, Kshitijaa, Meirav, Mieke, Nicolò, Nori, Robin, Salima, Sasha, Stef, and Zack), for creating the most incredible and wonderfully supportive environment.
I feel a deep sense of privilege to have been able to learn from you in these years.

To my team and friends from SUPSI, including, but not limited to: Fatima, Silvia, Enrico, Gianluca, Omran, Davide, Luca, Mirna, Edo, Lara, a different Davide (many of them), another Luca (too many of these too), Nico, Samu, Giada and many others, with whom I shared laughter, great food, card games, and dolce vita. 

To the Swiss National Science Foundation, as well as the GRC Career Grant of UZH for funding my PhD.

To all my family and friends.

\clearpage
\thispagestyle{empty}
\vspace*{\stretch{1}}
\begin{flushright}
    To my grandmother \textbf{Zeineb Garmadi}, who has never been to school, and who still \\managed to have four of her offspring\\ be called Doctor.\\
    \vspace{2 cm}
    To all the women, whose names couldn't make it through History\\ because they were busy bringing others to shine.
\end{flushright}
\vspace{\stretch{3}}
\begin{flushright}
    \textit{To Mima,}
\end{flushright}
\clearpage

{\hypersetup{linkcolor=black}\tableofcontents}

\chapter{Context}
\pagenumbering{arabic}

\textit{Parts of this chapter have been adapted from my thesis proposal.}
\section{Introduction}
\subsection*{The Societal Impact of Social Media}
% social media pros
The widespread accessibility of the internet has created unprecedented opportunities for communication, societal development, and innovation.
It has also opened new avenues for civic engagement and democratization.
Individuals and societies alike found in the internet, and in social media in particular, an unprecedentedly powerful instrument of emancipation \citep{lorenz2023systematic,tucker2017liberation}.

Since the early 2000s, online blogs critical of authoritarian regimes have given a voice to marginalized populations.
Although illiberal governments attempted to silence these voices by restricting access to online platforms such as YouTube \citep{stein2008access,deibert2010access}, they were caught off guard during the 2010s by the rapid and effective appropriation of social media by activists \citep{howard2011opening}.
Social media became a driving force behind the Arab Spring of 2011, which overthrew several authoritarian regimes in the region \citep{howard2011opening} and compelled others to loosen their grip in an attempt to retain power, as in Jordan, Oman, Morocco, and Qatar \citep{yom2012resilient}.
In this context, the early 2010s social media platforms, Facebook and Twitter in particular, were widely celebrated as a \textit{liberation technology} empowering citizens against oppression and injustice \citep{diamond2012liberation}.

% social media cons on politics and society
A few years later, however, the Cambridge Analytica scandal \citep{cadwalladr2018cambridge, hu2020cambridge, garry2021cambridge} reversed this narrative.
Social media platforms, and Facebook in particular, now stood accused of facilitating the manipulation of users' opinions and of tolerating foreign influence campaigns \citep{tucker2017liberation,tufekci2017twitter,woolley2017computational,lorenz2023systematic}.
This pattern has since recurred across numerous countries and electoral contexts.
Notable examples include the Brexit referendum \citep{howard2016bots,bastos2019brexit}, the 2024 Romanian presidential election \citep{gross2025romania}, and elections in Germany \citep{bradshaw2018global}.
Beyond Europe, documented cases include Taiwan \citep{maeseele2022taiwan,bradshaw2018global}, Brazil \citep{arnaudo2017computational}, Tunisia \citep{bradshaw2019inventory}, Senegal \citep{cinia2024africa}, and the Philippines \citep{bradshaw2019inventory}. \\
More broadly, the engagement mechanisms of social media are thought to have fostered polarization and filter bubbles \citep{cinelli2021echo,warner2010segmenting}.
The adverse effects of social media use are not confined to political influence, which is in itself deeply concerning; they also extend to public health.
Anti-vaccination narratives, which predate the global adoption of social media, spread more widely and more rapidly on these platforms, particularly during the Covid-19 pandemic, alongside unscientific and sometimes harmful ``alternative'' remedies for the virus \citep{ferrara2020misinformation,nogara2022disinformation}.
It has been estimated, for instance, that Covid-19 misinformation caused around 800 deaths, 5{,}876 hospitalizations, and 60 cases of complete blindness \citep{islam2020covid}.

The role of social media platforms in armed conflicts has been documented across multiple contexts.
Myanmar is arguably the most extensively studied case: scholars have argued that Facebook's algorithmic amplification of hate speech seeded by the military played a direct role in facilitating the 2017 Rohingya genocide \citep{yue2019weaponization,schissler2025beyond}.
Similar patterns have since been observed elsewhere.
During the 2020–2022 Tigray War in Ethiopia, the UN Special Adviser on the Prevention of Genocide warned that hate speech on social media was fueling the normalization of extreme violence \citep{carnegie2023,tesfi2023role}, and a subsequent lawsuit alleged that Meta had algorithmically amplified incitement to violence while employing as few as twenty-five content moderators for a country with eighty-five spoken languages \citep{carnegie2023}.
Likewise, the Russia–Ukraine war has been characterized as the first large-scale ``digital world war'', with research documenting coordinated pro-Russian disinformation campaigns in six languages that relied on emotionally charged narratives and deepfake technology to influence international public opinion \citep{lai2024}.
Since October 2023, the war in Gaza has raised parallel concerns: Human Rights Watch \citep{hrw2023} documented systemic removal of Palestinian documentation of violence, while Amnesty International \citep{amnesty2023} reported over-broad suppression of Palestinian accounts alongside insufficient moderation of dehumanizing content targeting Palestinians.
More broadly, moderation failures are unevenly distributed across linguistic communities, as content moderation resources remain concentrated in high-resource languages \citep{tonneau2026language}; this raises fundamental fairness concerns that compound the harms observed in these conflicts.

% social media cons on individuals
At the individual level, social media use has been associated with cyberbullying \citep{ray2024}, online harassment \citep{bansal2024}, non-consensual deepfake pornography \citep{umbach2024,diel2025}, and self-harm \citep{morales2023,tormoen2023}, as well as with the promotion of unattainable standards of physical appearance and performance.
An internal study conducted by Meta found that 13.5\% of teenage girls reported that Instagram worsened suicidal thoughts, and 17\% reported that it worsened eating disorders\footnote{\href{https://www.wsj.com/tech/personal-tech/facebook-knows-instagram-is-toxic-for-teen-girls-company-documents-show-11631620739}{https://www.wsj.com/tech/personal-tech/facebook-knows-instagram-is-toxic-for-teen-girls-company-documents-show-11631620739}}.
Independent scientific studies have since reported similar adverse effects of social media on adolescent girls \citep{choukas2022perfect,jarman2024direct}.
A recent study by the U.S. Centers for Disease Control and Prevention found that frequent social media use, reported by three out of four teenagers in the United States, was associated with a higher prevalence of bullying, persistent sadness and depression, and suicidal ideation \citep{young2024frequent}.

\subsection*{Limitations of Current Moderation Approaches}
Several attempts have been made to curb these harms and to improve the information ecosystem on social media.
For instance, Google introduced a fact-check search engine as well as a markup tool that allows fact-checking organizations to increase their visibility in search results \citep{lurie2019challenges}.
Under public pressure to moderate effectively\footnote{\href{https://www.techpolicy.press/using-science-to-guide-social-media-regulation/}{https://www.techpolicy.press/using-science-to-guide-social-media-regulation/}}, social media platforms implemented a range of policies to mitigate harms \citep{zannettou2021won,horta2023automated,jhaver2021evaluating}.
These interventions included temporary or permanent bans of users to reduce hate speech \citep{jhaver2021evaluating}, content removal to limit misinformation \citep{horta2023automated}, warning labels on sensitive content such as articles on Covid-19 \citep{zannettou2021won}, and reduced visibility of certain problematic communities, notably on Reddit \citep{horta2021platform}.

However, studies have shown that a number of these interventions do not benefit all users uniformly \citep{chandrasekharan2022quarantined,trujillo2022make}.
Some interventions may even produce the opposite of their intended effect.
For example, interventions aimed at mitigating toxicity can increase the toxicity of some users \citep{bail2018exposure,dias2020emphasizing,zollo2017debunking}.
Moreover, banning accounts or communities has led users to regroup on unmoderated fringe platforms \citep{horta2021platform}, where they may radicalize further.
This raises the question of why such policies fail.
One possible explanation for their limited effectiveness lies in their one-size-fits-all design.
Such interventions typically apply the same treatment to all users and overlook group dynamics in response to external events, including the intervention itself \citep{internet2020compaign}.
For instance, deplatforming\footnote{banning users from a platform} problematic influencers on Twitter \citep{jhaver2021evaluating} significantly increased the toxicity of a small group of supporters, while reducing the overall activity and toxicity of the remaining supporters.
These limitations reveal a substantial gap in our understanding of how users cope with online harms, how they respond to platform interventions, and which dynamics govern groups of interconnected users.

A further plausible reason for the ineffectiveness of interventions lies in the process by which these policies are designed in the first place \citep{cresci2022personalized}.
Most of the ineffective and counterproductive interventions were implemented on the basis of common-sense intuition \citep{bail2018exposure,guess2023reshares,guess2023social,horta2021platform}.
Although this approach is fast to implement and closely tied to the realities of online environments, its lack of scientific grounding has led to adverse consequences, harming rather than protecting users.
Deploying interventions solely on the basis of intuition therefore raises serious ethical concerns.

A better understanding of online user behavior, as well as alternative methods for designing, testing, and tuning intervention policies on social media, are therefore needed.

\subsection*{Simulation as a Testbed for Intervention Design}
Given their potential adverse effects, intervention policies should, as an ethical requirement, be carefully tested and tuned before large-scale deployment.
Such testing can take place in controlled environments, such as experiments or simulations.
In this context, however, experiments present two main drawbacks.
First, many of the relevant study designs would be unethical to conduct with human participants.
Second, even if experimental conditions close to those of real social media could be reproduced, scaling an experiment to a population large enough to capture group dynamics is practically infeasible, since online social networks typically comprise millions of nodes.
Simulations therefore offer a promising alternative.
Social media simulations have already shown promising results in approximating network dynamics \citep{truong2024quantifying} and in testing alternative scenarios \citep{butts2023mathematical}.
In parallel, a growing body of research employs generative AI, in particular Large Language Models (LLMs), as a surrogate for human participants \citep{argyle2023out,hamalainen2023evaluating}.
Accordingly, several social media simulations based on generative agents \cite{tornberg2023simulating,gao2023s3,ferraro2024agent,yang2024oasis,composta2025simulating,larooij2025can} have been developed and are being used for a range of applications, including the design of intervention policies \citep{grossmann2023ai,butts2023mathematical,tornberg2023simulating,larooij2025can}.
However, this rapid shift toward generative simulations has largely overlooked important aspects of their validation.
In particular, the extent to which such simulations reproduce human behavior on social media remains underexplored.
Simulators that have not been validated risk approximating human behavior poorly, which may lead to inaccurate conclusions about the effectiveness of the policies tested.

\subsection*{Research Objectives and Approach}
This thesis is motivated by the importance of mitigating online harms and by the limitations of current approaches to social media moderation.
To this end, I propose a two-step strategy towards designing more effective interventions. \\
First, I examine user behavior in response to online harms such as misinformation and toxicity, both on the web in general and on social media specifically.
How users cope with and protect themselves from online harms such as misinformation remains a particularly underexplored question (see Sec.~\ref{sec:und_user_behavior} for a full literature review).
A better understanding of these individual strategies would shed light on their effectiveness, the obstacles users encounter, and how users could be better supported in navigating the online environment safely.
At the group level, while prior work \citep{guess2020exposure,moore2023exposure} has underscored the importance of effective moderation around key events, how online communities respond to real-world events remains an open research question.\\
Second, I aim to strengthen current social media simulations by focusing on their validation.
Building on a review of the relevant literature (Sec.~\ref{sec:validation_GABMs}), I identify and address two aspects for which validation is lacking: group conversations on social media and cognitive biases.

Formally, the objectives of this thesis are:
\begin{itemize}
    \begin{tcolorbox}[colback=blue!8, colframe=blue!25, boxrule=0.5pt, arc=3pt]
        \item Goal 1: Understanding users' behavior online.
    \end{tcolorbox}
    \begin{tcolorbox}[colback=green!8, colframe=green!25, boxrule=0.5pt, arc=3pt]
        \item Goal 2: Validating LLMs for social media simulations.
    \end{tcolorbox}
\end{itemize}

This approach is intended to deepen the scientific understanding of user dynamics in relation to undesired online behavior.
In addition, it contributes to the design of reliable simulations of user interactions on social media and, ultimately, to more effective intervention policies.

\section{Literature review}

My thesis builds upon an extensive body of literature centered around six main topics.
We start by reporting \textit{(i)}~the impact of social media's undesired behavior on individuals and societies.
Then we present \textit{(ii)}~the intervention policies adopted by platforms to counteract them.
The limited effectiveness of these interventions leads us to investigate work on \textit{(iii)}~understanding users' behavior in online environments, as well as explore \textit{(iv)}~interventions suggested by independent research.
Acknowledging the complexity and the limits of experiments as a design method, we move to reviewing the literature on \textit{(v)}~social network simulations, and, finally, the topic of \textit{(vi)}~validating generative social simulations.

\subsection{Impact of undesired behavior online on individuals and society}

\subsubsection*{Polarization.}
One of the main concerning phenomena we observe online is \textit{polarization}.
Often defined as emerging clusters of like-minded individuals who engage in confirmation bias and curate narratives congruent with their beliefs \citep{simchon2022troll}, it is believed to be salient in social media platforms that deploy algorithmic news feeds \citep{cinelli2021echo}.
Polarization is believed to grow political radicalism \citep{warner2010segmenting}, increased ingroup bias \citep{amira2021group} and even different behavioral reactions to deadly pandemics \citep{gollwitzer2020partisan}.

\subsubsection*{Misinformation.}
\textit{Misinformation}, which is defined as the spread of false or misleading information \citep{lazer2018science}, is also suspected to compromise democratic processes.
Fake or manipulated content is nothing new: for instance, made-up press stories about purported life on the moon were already published in 1835 \citep{pennycook2021psychology}.
Nevertheless, the internet, and particularly social media, gave this phenomenon an unprecedented reach and impact.
Concerns about misinformation have become particularly important when orchestrated fake news campaigns were performed on social media to manipulate public opinion during the Brexit Referendum \cite{bastos2019brexit}, U.S. Elections \cite{badawy2018analyzing,guess2018selective,budak2019happened}, French Elections \cite{ferrara2017disinformation} and other political events across several countries \citep{woolley2017computational,yerlikaya2020social,gross2025romania,bradshaw2018global,maeseele2022taiwan}.
It is documented that misinformation is linked to major killings and war crimes \citep{yue2019weaponization,schissler2025beyond,carnegie2023,lai2024}.
Information and misinformation also play a crucial role in geopolitical events \citep{pierri2022does,ezzeddine2023exposing} as during the ongoing wars in Ukraine \citep{pierri2023propaganda}, Ethiopia \citep{tesfi2023role} and the Middle East \citep{dey2024coordinated,amnesty2023,hrw2023,tweissi2025gaza}.
Finally, misinformation had major consequences on public health, especially during the Covid-19 outbreak  \citep{ferrara2020misinformation,nogara2022disinformation}.

\subsubsection*{Toxicity and hate speech.}
Along with misinformation, social media is often blamed for fostering toxicity and hate speech \citep{van2021social,cinelli2021echo}.
Toxicity is defined as a rude, disrespectful, or unreasonable comment that is likely to make someone leave a discussion \citep{perspective}.
Hate speech represents ``any communication that is thought to include communications of animosity or disparagement of an individual or a group on account of a group characteristic such as race, colour, national origin, sex, disability, religion or sexual orientation'' \citep{nockleby2000hate}.
Toxicity and hate speech can have harmful consequences on online discussions and are susceptible to translating into real-world violence \citep{gallacher2021online}.
They are prospering on several online platforms \citep{bartlett2014anti}.
This spreads hatred towards groups of people based on their race, ethnicity, sexual orientation, gender or religion \citep{mendel2012does}.
Toxicity is closely related to online harassment.
It refers to a broad spectrum of abusive behaviors enabled by technology platforms and used to target a specific user or a group of users.
It includes, but is not limited to, flaming, doxing, impersonation and public shaming \citep{blackwell2017classification}, and more recently deepfake nudes.
Online harassment is susceptible to increase victims' psychological distress \citep{ronson2016so} and relationship struggles \citep{phillips2015we}.
Finally, evidence from \citet{abi2020smartphones} shows that the use of smartphones and social media increases mental distress, self-injurious behavior and suicide rates among youth.
The effects seem to be greatest among girls \citep{choukas2022perfect,jarman2024direct}.

\subsection{Intervention policies by platforms and their limitations}
\label{sec:interventions_platforms}

% interventions
To address these harms, social media platforms introduced some moderation strategies that aim at mitigating these problems.
Most of these interventions follow a one-size-fits-all approach, as policies are equally applied to all users \citep{cresci2022personalized}.
For instance, Twitter/X, Facebook and Instagram attached labels to disputed posts \citep{zannettou2021won}, automatically removed content breaching community guidelines \citep{horta2023automated} and banned misbehaving users, groups and pages \citep{jhaver2021evaluating}.
WhatsApp, to limit misinformation spread, implemented a cap on how many people or groups a message can be forwarded to\footnote{\href{https://www.technologyreview.com/2019/09/26/434/whatsapp-disinformation-message-forwarding-politics-technology-brazil-india-election/}{https://www.technologyreview.com/2019/09/26/434/whatsapp-disinformation-message-forwarding-politics-technology-brazil-india-election/}}.
Pinterest blocked the search for anti-vaccination content, and Reddit quarantined and banned toxic communities \citep{horta2021platform,saleem2018aftermath,trujillo2022make}.
Wikipedia, though not considered a typical social media platform, does have a talk page associated with every Wikipedia page where page editors communicate with each other.
The platform moderates disruptive behavior by temporarily blocking problematic users \citep{wikipediaBlock}.
In 2019, Instagram introduced a feature that warns users before they post content that appears similar to previously reported hate and harassment \citep{instagram2019bullying}.

% limitations
As reasonable as they seem, the effectiveness of many of these interventions remains limited \citep{chandrasekharan2022quarantined,horta2021platform,trujillo2022make}.
Some research goes further and highlights an opposite effect to the desired one \citep{bail2018exposure,dias2020emphasizing,zollo2017debunking}.
For instance, \citet{trujillo2023one} assessed the moderation interventions (quarantining then banning) on the r/The\_Donald subreddit on Reddit.
They found that, even though, on a community level, toxicity reduced, the effect is associated with extreme and diversified user-level reactions, meaning that the interventions led to a decrease in toxicity for some users but an increase in adversarial behavior among others.
At the same time, they showed that these interventions gave way to sharing less factual and more politically biased news, an unintended consequence of moderation.
Temporary blocking on Wikipedia turned out to have heterogeneous effectiveness on users.
In fact, the study of \citet{chang2019trajectories} reveals that the effectiveness of this measure is tied to factors rooted both in the characteristics of the blocked individual users and in whether they perceived the block to be fair and justified.
In a study on deplatforming as an intervention strategy on Twitter \citep{jhaver2021evaluating}, the authors found that although deplatforming problematic influencers helped reduce the overall activity and toxicity levels of supporters, a small group of supporters significantly increased both their activity and toxicity levels.
Additionally, the authors highlighted that deplatforming influencers reduced the activity levels of hundreds of their supporters, which harms the financial interests of platforms, introducing the broader question of platform incentives to implement effective moderation.
These studies provide some examples indicating considerable limitations of the one-size-fits-all approaches, as they can harm some users while benefiting others.

\begin{tcolorbox}[colback=white, boxrule=0.5pt, arc=3pt]
Failure in successful moderation of social media content underlines mainly two needs.
First, it is clear that more efforts should be oriented towards understanding how users cope with online challenges.
Second, intervention policies should necessarily be evaluated experimentally rather than implementing them based on intuitive appeal \citep{dias2020emphasizing}.
In the next sections, I relate some works in the matter.
\end{tcolorbox}

\subsection{Understanding users' behavior in online environments}
\label{sec:und_user_behavior}
In this section we report the relevant literature around users' behavior online.
This is a rich literature spanning over several topics, mainly: polarization and the role of user behavior, understanding misinformation spread, users' susceptibilities to misinformation, social influence and anti-social behavior.
We present the most important related papers in this section, and conclude with a paragraph highlighting the gaps that persist nevertheless in the field.

\subsubsection*{Polarization and the role of user behavior.}
In an attempt to understand how users interact with online information, the authors of \citet{wojcieszak2022avenues} examine how internet users arrive at news and what kinds of news they encounter.
Relying on web browsing history records from 636 social media users in the U.S. paired with self-reported survey data, they found that visits to news websites account for only 2 percent of the total number of visits to URLs, a share unevenly distributed among users.
Additionally, they show that the most widespread ways to access news are search engines and social media.
These avenues are found to increase dissimilar news exposure compared to accessing news websites directly, suggesting that online search and social media browsing are likely to tailor filter bubbles and polarization.

Focusing on Google Search, \citet{robertson2023users} found that exposure to and engagement with partisan or unreliable news on Google Search are driven not primarily by algorithmic curation but by users’ own choices.
A similar observation was made in an early study on Facebook's algorithm and polarization \citep{bakshy2015exposure}.
The authors found that it was actually the individuals' choices that played a stronger role in building their filter bubbles.
However, not all studies agree on clearing algorithmic curation of its contribution to polarization.
A more recent study, again on Facebook \citep{gonzalez2023asymmetric}, found high ideological segregation across groups and an asymmetry between conservatives and liberals, with a substantial corner of the news ecosystem consumed exclusively by conservatives.
In addition, the work from \citet{tornberg2022digital} provides a causal mechanism to explain the rise of polarization by identifying how digital media may drive a sorting of differences and raise affective polarization.

\subsubsection*{Understanding misinformation spread.}
A foundational work on understanding misinformation spread on online social networks is the work of \citet{vosoughi2018spread} on the spread of true and false information on Twitter.
This study followed the spread of about 126,000 fact-checked true and false news stories from 2006 to 2017.
The authors provide unprecedented insights on how true and false narratives spread on social media as well as on users' reactions to them.
They found that falsehood diffused significantly farther, faster, deeper and more broadly than the truth in all categories of information.
Their study also suggests that novelty may be the driver of the spread of some news more than others.
In addition, when analyzing users' comments to these stories, they found that false stories inspired fear, disgust, and surprise in replies, while true stories inspired anticipation, sadness, joy, and trust.\\
\citet{del2016spreading} focused on Facebook instead, analyzing how conspiracy theories vs. scientific news diffuse through different communities.
They found that the two types of content follow distinct diffusion patterns and that users who engage with one rarely cross over to the other, an early empirical mapping of information bubbles.

\subsubsection*{Users' susceptibilities to misinformation.}
Interestingly, not all users are exposed to and engage with fake news the same way.
Literature reports differences across age and political orientation \citep{grinberg2019fake,guess2020exposure,guess2019less,moore2023exposure,gonzalez2023asymmetric}, and exhibit temporal variability \citep{teng2022characterizing}.

For instance, \citet{grinberg2019fake} found that engagement with fake news sources on Twitter around the 2016 U.S. presidential election was extremely concentrated.
Only 1\% of individuals accounted for 80\% of fake news source exposures, and 0.1\% accounted for nearly 80\% of fake news sources shared.
Even though individuals most likely to engage with fake news sources were conservative leaning, most people across the political spectrum had their news exposure essentially coming from reliable mainstream media outlets.
A similar observation came from \citet{guess2020exposure}, where it was found that misinformation websites around the 2016 U.S. elections made up a small share of people's information diet on average, while Trump supporters were engaging significantly more with these websites \citep{guess2019less}.
The trends during the 2020 U.S. elections were not very far from those during 2016: a decrease in the overall amount of exposure to misinformation, but with conservatives remaining more exposed than others \citep{moore2023exposure}.

In a related study, \citet{nikolov2021partisanship} suggests that political partisanship, echo chambers, and vulnerability to misinformation are correlated.
Therefore, the effects of echo chambers and political partisanship on vulnerability to misinformation are confounded.
To disentangle their effects, the authors performed a regression analysis.
Their findings challenge prior findings suggesting that misinformation is mostly widespread among conservative spheres \citep{grinberg2019fake,guess2020exposure,guess2019less,moore2023exposure,gonzalez2023asymmetric}.
They found instead that vulnerability to misinformation is most strongly influenced by partisanship for both left- and right-leaning users.

Finally, a consensus exists that older users are significantly more likely to adhere to misinformation narratives \citep{grinberg2019fake,guess2019less}.
In fact, users over 65 shared nearly seven times as many articles from fake news domains as the youngest age group \citep{guess2019less}.

% // characterizing user susceptibility to covid-19 misinformation on twitter \citep{teng2022characterizing} 
%// How Twitter data sampling biases US voter behavior characterizations \citep{yang2022twitter} => observations could be nuanced
%// The spreading of misinformation online Michela Del Vicario, Alessandro Bessi, Fabiana Zollo, +4 , and Walter Quattrociocchi: https://www.pnas.org/doi/full/10.1073/pnas.1517441113

\subsubsection*{The psychology of fake news.}
Another set of studies focused rather on characterizing users' susceptibility to fake news.
The findings state that belief in fake news may be driven, to some extent, by a general tendency to be overly accepting of weak claims \citep{pennycook2020falls}; and a higher emotional intelligence score is associated with better fake news detection ability \citep{preston2021detecting}.
Additionally, studies show that, contrary to a common narrative around confirmation bias \citep{kim2019combating}, people are ``better'' at discerning truth from falsehood (despite greater overall belief) when evaluating politically concordant news \citep{pennycook2021psychology}.
Instead, poor truth discernment is associated with lack of careful reasoning and relevant knowledge, and the use of heuristics such as familiarity \citep{pennycook2021shifting}. 

\subsubsection*{Perception of news articles.}
On a news article level, some studies attempted to understand how the presented news affects the user's perception of it.
\citet{kim2019combating} showed that the article source's rating of reliability influenced social media users' beliefs in the news presented.
Still, expert and other users' ratings of the article itself had a stronger effect on the user's judgment of it than the rating of the source.
Another study \citep{burns2021mixed}, on the contrary, found that source information and presentation have limited influence on participants' judgments of real news articles as fake.
Intuitively, the same study showed that the less participants thought the article presented a fair, balanced, and evidence-based view, the more likely participants were to judge it as fake news.

\subsubsection*{Social influence.}
Social influence refers to the process by which an individual's attitudes, beliefs, or behaviors are shaped by the actions, opinions, or mere presence of others \citep{cialdini2004social}.
In the context of social media, it captures the extent to which exposure to peers' activity — such as product adoption, content sharing, or opinion expression — affects a user's own decisions.
Early studies on social influence on social media from \citet{aral2012identifying} showed, through a study on 1.3 million Facebook users, that younger users are more susceptible to influence than older users, men are more influential than women, women influence men more than they influence other women, and married individuals are the least susceptible to influence in the decision to adopt the product offered.
Additionally, they observed that influential individuals are less susceptible to influence than non-influential ones and that they cluster in the network while susceptible individuals did not.
Taking a moral psychology approach,  \citet{brady2017emotion} studied social influence on social media by focusing on the spread of moral and political ideas or what they called ``moral contagion''.
They found that the presence of moral-emotional words in messages increased their diffusion by a factor of 20\% for each additional word.
Furthermore, they observed that moral-emotional language increased diffusion more strongly within liberal and conservative networks, and less between them.

\subsubsection*{Antisocial behavior.}
\citet{cheng2015antisocial} characterize antisocial behavior in three online discussion communities.
They find that problematic users tend to concentrate their efforts in a small number of threads, are more likely to post irrelevantly, and are more successful at garnering responses from other users.
In addition, they write worse over time while becoming less tolerated by the community.
Antisocial behavior tends to be exacerbated by harsh community feedback.
Moreover, the authors' analysis reveals distinct groups of users with different levels of antisocial behavior that can change over time.
More on characterizing hateful users' behavior, a study grouping more than 100,000 Twitter users \citep{ribeiro2018characterizing} shows that hateful users differ from normal ones in terms of their activity patterns, word usage as well as network structure.
The authors also observe that hateful users are densely connected.
Similar patterns were observed on Reddit in a study by \citet{kumar2023understanding} measuring around 929K accounts that post toxic comments on Reddit over an 18-month period.
The authors identified three distinct classes of abusive accounts: occasional abusers (71.7\% of the accounts), moderate abusers (24.1\% of the accounts) and serial abusers (4.3\% of the accounts).
The latter class, however, makes up 33.3\% of all comments on Reddit.
Additionally, the authors found that toxic comments account for a relatively small fraction of the content but remain highly visible on the platform: 55.2\% of Reddit accounts interact with toxic comments.

\begin{tcolorbox}[colback=blue!8, colframe=blue!25, boxrule=0.5pt, arc=3pt]
\subsubsection*{What is missing?}
As lengthy and rich as the literature related to users' behavior in online environments is, findings do not always agree \citep{grinberg2019fake,guess2020exposure,guess2019less,moore2023exposure,gonzalez2023asymmetric,kim2019combating,nikolov2021partisanship}, suggesting a need for further investigations.
Among the topics related to online harms, understanding how users cope with online challenges remains highly unexplored.
In other words, we lack an understanding of how users behave when they attempt to protect themselves from adversarial online environments, for instance misinformation.
Getting insights on the matter helps assess how effective individual users' strategies are, what challenges they face, and, most importantly, how to assist them in the process towards remaining in a safe and healthy online system.
Therefore, the topic of how users deal with misinformation and fact-checking will be addressed in Chap.~\ref{paper_1} of this thesis.
On a group level this time, as works such as those of \citet{guess2020exposure} and \citet{moore2023exposure} highlight the stakes of efficient moderation around specific events, an interesting angle of research about users' reactions to real-world events remains underexplored.
To do so, we explore, in Chap.~\ref{paper_2}, the dynamics of toxic behavior around vaccination campaigns.
\end{tcolorbox}

We move now to reviewing the literature on intervention policies on social media. 

\subsection{Research on intervention policies}
\label{sec:interventions_research}

\subsubsection{Combating misinformation.}
A number of platform-independent studies found promising results to reduce harms on social media.
For instance, \citet{pennycook2020fighting} found that a simple accuracy reminder at the beginning of a social media session tripled the truth discernment of users when evaluating the accuracy of headlines on social media.
In a related study \citep{pennycook2021shifting}, the authors showed that this nudging procedure increases the quality of the reshared news, subsequently reducing the spread of misinformation.
In \citet{jackson2022learning}, the authors demonstrated that caps on how many times a message is forwarded, as well as on the number of users to which the message is forwarded, drastically limited the spread of misinformation in a network.
The review of \citet{pennycook2021psychology} suggests that crowdsourcing veracity ratings can be leveraged to improve social media ranking algorithms.
\citet{kim2019combating} found that rating the source of articles spreading on social media is a viable measure against fake news, especially if the article is rated by experts or other users.
However, rating the sources of the articles led users to be more skeptical of sources without ratings, even with instructions to the contrary.
A similar effect with perceived accuracy is reported in \citet{pennycook2020implied}, where attaching warnings to a subset of fake news headlines increased the perceived accuracy of headlines without warnings.
\citet{jahn2025perspective} investigate instead the effectiveness of friction, a behavioral design measure that makes the sharing of content more cumbersome.
They find, through an Agent-Based Model, that friction could significantly increase the average quality of posts when combined with learning.

\subsubsection{Studies on polarization.}
Along with misinformation, several studies explored the impact of some algorithmic treatments on polarization.
\citet{bail2018exposure}, for instance, show that exposing social media users to opposing views backfires into increasing political polarization.
\citet{smith2025inoculation} show that inoculation significantly reduced self-reported engagement with polarizing stimuli.
In parallel, in a series of studies on polarization in collaboration with Meta, researchers found that, contrary to what one might expect, reducing exposure to like-minded content \citep{nyhan2023like}, removing reshared content from the Facebook feed \citep{guess2023reshares}, or showing posts in reverse chronological order \citep{guess2023social} did not impact political polarization.
However, \citet{garcia2023effect} argue that this absence of effect is not surprising as the previously mentioned studies took place in late 2020 around the U.S. presidential election that year, a period with higher political communication than normal, and when it is harder to change political opinion during a polarizing election.
Clues on the matter can come from a global collective behavior approach \citep{bak2021stewardship} which demonstrates, like in climate change actions, that an absence of an effect on specific subjects or groups may not indicate its inefficiency but rather underlines the need of a collective adoption of the intervention to be able to really assess the impact of the treatment. \\
At the same time, attempting to mitigate one harm may disrupt users' experience and behavior in other aspects.
For instance, removing re-shares, even though it reduced exposure to untrustworthy sources, did increase exposure to uncivil content \citep{guess2023reshares}.
Instead, using reverse chronological order on Facebook and Instagram feeds had the concerning effect of increasing exposure to misinformation \citep{guess2023social}.

\begin{tcolorbox}[colback=white, boxrule=0.5pt, arc=3pt] %colback=yellow!8, colframe=yellow!25,
%\paragraph{Towards a different approach for designing interventions.} 
These studies all rely on curated experiments subject to rigorous ethical guidelines and controls.
However, their findings rarely agree on the best approach to mitigate one harm while not exacerbating others.
This indicates that designing appropriate interventions is much more complex than implementing common sense policies.
These studies invite us to move towards more comprehensive and controlled testing systems than control-treatment experiments -- a method often limited in the exploration space due to ethical norms -- to enable careful design and tuning of intervention policies.
In this context, simulation as a method is a promising alternative.
Simulations become even more appealing to researchers and policy makers as, with the changes in the social media platforms' priorities\footnotemark{} and the practical blocking of researchers' access to public social media data in early 2023\footnotemark{}, simulation becomes the most accessible method for studying social media moderation.
In the following section, I detail the topic of social network simulations.
\end{tcolorbox}
% footnote texts for the two \footnotemark{} inside the box above
\makeatletter
\addtocounter{footnote}{-1}\addtocounter{Hfootnote}{-1}
\xdef\Hy@footnote@currentHref{Hfootnote.\the\value{Hfootnote}}
\footnotetext{Twitter/X and Meta decided in 2022 and early 2025 respectively to end their third-party fact-checking program on Facebook and Instagram, replacing it with user-generated Community Notes.
See \href{https://edition.cnn.com/2025/01/07/tech/meta-censorship-moderation}{https://edition.cnn.com/2025/01/07/tech/meta-censorship-moderation}.}
\stepcounter{footnote}\stepcounter{Hfootnote}
\xdef\Hy@footnote@currentHref{Hfootnote.\the\value{Hfootnote}}
\footnotetext{\href{https://www.techpolicy.press/twitter-api-changes-set-to-disrupt-public-interest-research/}{https://www.techpolicy.press/twitter-api-changes-set-to-disrupt-public-interest-research/}}
\makeatother

\subsection{Social network simulations}
Simulations of social media have been the center of scholarly interest for several years now.
They present a safe and controlled environment where intervention policies can be tested and tuned before deployment on empirical networks.
They often follow an Agent-Based Model (ABM), where the user is represented by an agent in the model, acting like a user would (resharing, posting, commenting, following...).
These simulations can be classified into \textit{network-centered} and \textit{user-centered}.

\subsubsection{Network-centered simulations}
% network-centered simulations
This type of simulations focuses on the network functioning as a whole.
It tends to replicate the dynamics of the network and measure the global behavior or the overall outcome of a specific treatment.
For instance, \citet{dordevic2016combating} build a theoretical framework based on graph theory to simulate different scenarios of misinformation spread.
This framework is extended by \citet{safieddine2017spread} into computational simulations to measure the role of groups rather than individual users in misinformation spread. 

A mathematical model of disinformation on online social networks built by \citet{butts2023mathematical} was used to assess the effectiveness of mitigation policies.
They find that content moderation achieved by removing randomly selected agents who spread disinformation is comparable to that achieved by removing highly influential agents.
Hence, they show that removing disinformation anywhere in a network could be an effective way to counter disinformation.
In addition, the authors found that an education strategy that increases public skepticism was more effective than one that targets already biased agents.
However, successful counter-campaign strategies required a substantial population of agents to influence other agents to oppose disinformation.
\citet{truong2024quantifying} use an ABM to set up a simulation of Twitter/X-like social networks called \textit{SimSoM}.
They run different experiments to study several bot manipulation strategies.
They show that randomly targeting users in the network and getting them to follow malicious bots is the most effective strategy to decrease the information quality in the whole network.

\begin{tcolorbox}[colback=white, boxrule=0.5pt, arc=3pt]
The main focus of \citet{butts2023mathematical} and \citet{truong2024quantifying} is on the network dynamics.
It considers all agents as interchangeable entities.
On average, all agents act the same way following the model's probabilistic parameters.
However, as seen in Sec.~\ref{sec:interventions_platforms}, users react differently to interventions.
Network-centered simulations then present a limitation when testing the intervention policies' impact on different users.
To fill this gap, recent efforts have been made towards building user-centered social media simulations.
\end{tcolorbox}

\subsubsection{User-centered simulations}
\label{sec:agent_simulations}

\paragraph{LLMs for simulating humans}
The latest advances in Large Language Models (LLMs) bring the promise of generative ABM, where LLMs and ABMs are combined to create simulations of collective behavior in which agents communicate through text.

Research utilizing LLMs in social sciences and Human Computer Interaction (HCI) has demonstrated high role-play capabilities of these models \citep{mei2023turing,hamalainen2023evaluating,bubeck2023sparks,grossmann2023ai}.
For instance, \citet{mei2023turing} make GPT-4 respond to a traditional Big-5 survey to measure psychological traits and undergo a suite of classic behavioral games.
Their study suggests that GPT-4 exhibits behavioral and personality traits that are statistically indistinguishable from a random human from tens of thousands of human subjects from more than 50 countries.
At the same time, behaviors from GPT-4 are often distinct from average and modal human behaviors, in which case they tend to behave on the more altruistic and cooperative end of the distribution.
\citet{hamalainen2023evaluating} find that GPT-3 yields believable accounts of HCI experiences.
In the field of persona simulation --agents prompted to follow specific attributes--, \citet{argyle2023out} present a methodology called \textit{silicon sampling}, to tune a language model in a way that it realistically represents a target population.
A more recent work from Chan et al. \citep{chan2024scaling} presents a novel persona-driven data synthesis methodology using LLMs to create diverse synthetic data.
They introduce \textit{Persona Hub}\footnote{\href{https://github.com/tencent-ailab/persona-hub}{https://github.com/tencent-ailab/persona-hub}}, a collection of 1 billion diverse personas automatically curated from web data.\\
In \citep{park2023generative}, the authors build on LLMs to simulate a social system of generative agents mimicking human behavior.
The agents wake up, cook breakfast and head to work.
Artists paint, authors write, and agents interact with each other, form opinions and have conversations.
To do so, they build an architecture that extends an LLM to store the complete record of the agent's experiences, synthesize those artificial memories over time into reflections, and retrieve them dynamically to plan behavior.
Their simulation produces believable individual and emergent social behaviors. \\
The literature presented in this paragraph provides positive indicators when it comes to the use of LLMs in simulating social media.

\paragraph{Social simulations with LLMs.}
Rather than simulating the network dynamics, the user-centered simulations aim at simulating the individual user's behavior in social settings.
Efforts to emulate users' behavior using Natural Language Processing (NLP) are introduced by \citet{betz2021natural}.
In this work, the authors make use of AI and computational linguistics models to simulate collective deliberation of users in conversations.
Shortly after, generative ABMs powered by LLMs have become state-of-the-art in social simulations.
Building on the foundational work on believable generative agents of \citet{park2023generative}, researchers have rapidly adopted this approach across a range of social simulation studies \citep{tornberg2023simulating,gao2023s3,ferraro2024agent,yang2024oasis,composta2025simulating,larooij2025can}.\\
One of the first papers implementing LLMs in ABM for social media simulations is the work of \citet{tornberg2023simulating}.
They create personas using the American National Election Study to populate the social media.
Their system is used to evaluate different news feed algorithms in relation to the proliferation of toxic discourse.
They find that bridging algorithms, which highlight content liked by users from opposite political views, promote more constructive and less toxic conversations.
However, they build their conclusions on a system which was not evaluated.
In other words, they do not perform any assessment of the extent to which their system realistically emulates users' individual and collective behavior.
Hence, this weakens the work's conclusions.
Nevertheless, \citet{tornberg2023simulating} remains an important study highlighting the promising capabilities of generative ABM for simulating social media.\\
The work of \citep{gao2023s3} ($S^3$) lays the foundation of using LLMs for simulating social media.
They quantitatively demonstrate the realistic behavior of LLM-agents related to information propagation and the manifestation of attitudes and sentiment.
However, the persona creation in $S^3$ is limited to generic demographic attributes such as gender or occupation.
In addition, the agents' interactions in $S^3$ remain unrealistic and simplistic, as every user is uniformly exposed to all others.
Moreover, the agents' abilities to exhibit community-level phenomena are not studied.\\
The work of \citep{ferraro2024agent} acknowledges and addresses the previously mentioned limitations of \citep{gao2023s3}.
In the proposed framework, they initially construct an environment using real-world social network data.
They propose an \textit{Agent Characterization Module} to create different personas.
The simulation unfolds subsequently into two cyclical components: a \textit{Reasoning Module} which emulates the agent's choice of action (generating original content, resharing content from other agents, or remaining inactive) and an \textit{Interaction Module} that stores the agent's past behavior and manages the content to which the agent is exposed, i.e., the recommender system of the news feed.
\citet{ferraro2024agent} also assess their framework by thoroughly evaluating the extent to which the LLMs represent the interests of the users they impersonate and by studying the communities and the network structure their system creates.\\
Similarly, \citet{yang2024oasis} proposes OASIS, a generalizable and scalable social media simulator.
It is designed based on real-world social media platforms, incorporating dynamically updated environments (i.e., dynamic social networks and post information), diverse action spaces (i.e., following, commenting), and recommendation systems (i.e., interest-based and hot-score-based).
Additionally, OASIS supports large-scale user simulations, capable of modeling up to one million users.

\begin{tcolorbox}[colback=white, boxrule=0.5pt, arc=3pt]
Even if the presented papers in this section provide valuable tools and insights to study potential social media interventions, the validation aspects of these simulations remain limited.
In other words, they lack a thorough evaluation of the simulation's faithful replication of real human behavior on social media.
In the next section, we review the current state of the art in relation to validating LLMs for social media simulations.
\end{tcolorbox}

\subsection{Validating generative ABMs} 
\label{sec:validation_GABMs}

\subsubsection{Attempts of validation.}
Some work has already attempted to validate some aspects of their simulations \citep{de2023emergence,gao2023s3,ferraro2024agent,yang2024oasis, orlando2025can,composta2025simulating,cau2025selective,pagan2025computational}.\\
For instance, \citet{de2023emergence} highlight interesting properties in the interactions between LLMs.
They analyze the interaction of multiple generative agents using GPT3.5-turbo.
They find that these agents exhibit collective phenomena intrinsic to human societies such as the emergence of scale-free networks.\\
\citet{ferraro2024agent} build a generative ABM model to simulate social media.
They assess their framework and demonstrate that LLM-agents accurately replicate similar linguistic patterns as well as political clustering. \\
\citet{composta2025simulating} investigate the behavior of LLM-based agents in a simulated microblogging social network.
They found that LLM agents generate coherent content, form connections, and build a realistic social network structure.
However, their generated content displays less heterogeneity in tone and toxicity compared to real data.
They also find that LLM-based opinion dynamics evolve over time in ways similar to traditional mathematical models.\\
\citet{larooij2025can} create a minimal platform using LLMs in an ABM where agents can post, repost, and follow each other.
They find that the resulting following-networks reproduce three well-documented dysfunctions: partisan echo chambers; concentrated influence among a small elite; and amplification of polarized voices – creating a ``social media prism'' that distorts political discourse.
They test several interventions in an attempt to mitigate the above-mentioned dysfunctions.
Their results range from modest improvements to worsened outcomes.
The authors conclude by arguing that meaningful reform will require rethinking the foundational dynamics of platform architecture. \\
Finally, \citet{pagan2025computational} present a computational framework to systematically evaluate differences between LLM-generated social media and human replies.
Their results reveal persistent divergences between human and LLM-generated replies, especially in affective and stylistic dimensions.
However, they also showcase clear gains in realism from stylistic conditioning, context-aware prompting, and fine-tuning.

% summarize the validation levels
\begin{tcolorbox}[colback=white, boxrule=0.5pt, arc=3pt]
Put together, these studies demonstrate LLMs' promise as surrogates for human participants, reproducing \textit{interaction} and \textit{linguistic patterns} \citep{ferraro2024agent,yang2024oasis}, \textit{coherent content generation} \citep{composta2025simulating}, and \textit{emotional} and \textit{attitudinal responses} \citep{gao2023s3}.
At the network level, LLMs reproduce social phenomena such as \textit{homophily} \citep{ferraro2024agent}, the \textit{friendship paradox} \citep{orlando2025can}, \textit{opinion dynamics} \citep{cau2025selective}, \textit{scale-free} network structures \citep{de2023emergence}, \textit{political clustering} and \textit{echo chambers} \citep{ferraro2024agent,larooij2025can}, and concentrated influence among elite agents \citep{larooij2025can}.
That said, limitations remain, including difficulty \textit{reproducing toxic behavior} and \textit{limited content diversity} \citep{composta2025simulating,pagan2025computational}.
\end{tcolorbox}

\subsubsection{Validation frameworks.}
Despite the studies mentioned above, the overall reliability of generative ABM to simulate online conversations among various individuals remains under-explored.
In many cases, it is the absence of a clear baseline or the limited access to empirical data that can make this task challenging \citep{larooij2025large}.
In a recent survey, \citet{larooij2025large} find that validation remains poorly addressed in generative social simulations, and that even the most rigorous approaches fail to adequately demonstrate \textit{operational validity}.
The latter states that the purpose of validation is for the model to match the underlying mechanisms of the object over the domain of the model’s intended applicability \citep{sargent2010verification}.
In the context of social media simulations, to quote \citet{larooij2025large}, their purpose ``tend(s) to test the effect of affordances or algorithms on social dynamics on social media.
Yet, the validation tends to focus on whether the synthetic text produced shares some superficial syntactical features with real-world social media text.''\\
A similar conclusion was drawn by \citet{zhou2025pimmur}, whose survey also highlights that most current studies fail to satisfy the PIMMUR principles as they introduce them in the survey: \textit{Profile, Interaction, Memory, Minimal-Control, Unawareness,} and \textit{Realism}.
They state that without methodological rigor, results from LLM-based simulations will remain prone to artifacts of design, overfitting to prompts, or systemic biases, rendering findings unreliable.\\
Similarly to \citet{zhou2025pimmur}, in the work of \citet{sen2025validating}, the authors introduce a framework to guide the validation of LLM-based simulations.
They provide a checklist of questions to address, split across several levels: \textit{input, process, output} and \textit{LLM-specific dimension}.

% highlight the gap
\begin{tcolorbox}[colback=green!8, colframe=green!25, boxrule=0.5pt, arc=3pt]
    \paragraph{What's missing?}
Considering all this, in my thesis I aim to validate unexplored aspects of generative ABM.
In a first contribution to the topic, I address the question of group conversations, namely the extent to which LLMs, collectively, are capable of mimicking human conversations in social media settings (See Chap.~\ref{paper_3}).
In a second contribution, I address some aspects of validating cognitive biases present in humans and closely intertwined with misinformation adoption (See Chap.~\ref{paper_4}).
\end{tcolorbox}

\section{Contributions}

My thesis includes four papers, with two papers focusing on each of the two goals of the thesis.
When attempting to understand users' behavior online \textbf{(Goal 1)}, I focus on two different aspects of the problem: \textcolor{custompink}{online search} in \citet{bouleimen2024online}, and \textcolor{custompink}{communities on social media} in \citet{bouleimen2023dynamics}.
When addressing \textbf{Goal 2}, I specifically focus on validating the \textcolor{custompink}{group conversations} \citet{bouleimen2026collective} and the \textcolor{custompink}{cognitive bias} aspects in LLMs \citet{bouleimen2026illusory}.
A summary of the papers included in my thesis as well as the gaps they fill and the main take-aways are presented in Tab.~\ref{tab:contributions}.
I detail my contributions in Sec.~\ref{sec:goal_1} and~\ref{sec:goal_2}.

\begin{table}[]
{\scriptsize
\setlength{\tabcolsep}{4pt}
\begin{tabularx}{\linewidth}{>{\centering\arraybackslash}p{0.8cm}
                              >{\RaggedRight}p{1.6cm}
                              >{\RaggedRight}p{1.5cm}
                              >{\RaggedRight}p{3.0cm}
                              >{\RaggedRight}p{1.5cm}
                              >{\RaggedRight}X}
\toprule
Goal & \textcolor{custompink}{Aspect} & Paper & Gap it fills & \textcolor{customblue}{Method} & \textcolor{customgreen}{Main take-aways} \\
\midrule
\multirow[c]{2}{*}{\rotatebox{90}{\parbox[c]{3.3cm}{\centering Understanding users' behavior online}}}
  & online search
  & \citet{bouleimen2024online}
  & How users deal with misinformation and fact-checking in relation to online search.
  & Experiment
  & Online search helps to confirm true news but not as much to refute false ones; moderation needs to happen on a platform level as users struggle to protect themselves from potential harms.  \\[6pt]
\cmidrule{2-6}
  & communities on social media
  & \citet{bouleimen2023dynamics}
  & Exploring inter- and intra-community toxicity dynamics around specific controversial events.
  & Data and network analysis
  & A change in the paradigm when designing intervention policies; moving from how to block problematic users to how to keep everyone in the conversation in the first place. \\
\midrule
\multirow[c]{2}{*}{\rotatebox{90}{\parbox[c]{3.3cm}{\centering Validating generative ABMs for social media simulations.}}}

  & Group conversations
  & \citet{bouleimen2026collective}
  & Validating conversations from LLMs interactions in social media settings.
  & Experiment
  & LLMs can be a suitable proxy to mimic human conversation in social media simulations. \\[6pt]
\cmidrule{2-6}

  & Cognitive biases
  & \citet{bouleimen2026illusory}
  & Investigating whether LLMs reproduce the Illusory Truth Effect in social media simulations.
  & Simulations
  & Unlike humans, LLMs do not systematically display the Illusory Truth Effect in social media simulations.
  One needs to be cautious when drawing conclusions from simulations of misinformation spread using generative ABMs. \\
\bottomrule
\end{tabularx}}
\caption{Summary of my contributions.}
\label{tab:contributions}
\end{table}

\begin{tcolorbox}[colback=blue!8, colframe=blue!25, boxrule=0.5pt, arc=3pt]
        \subsection{Goal 1: Understanding users' behavior online.}
    \label{sec:goal_1}
\end{tcolorbox}

\subsubsection*{Online search is more likely to lead youth to validate true news than to refute false ones}
In \citet{bouleimen2024online}, I investigate young people's behavior when confronted with false or true information online.
We designed an \textcolor{customblue}{experiment} with young participants, mostly aged between 14 and 19.
Every participant had to perform a number of tasks.
These tasks included: \textit{(i)} assessing the accuracy of a presented social-media-like headline with article snippet and picture, \textit{(ii)} browsing online to get more information about the provided piece of news (i.e., Googling), and \textit{(iii)} assessing again the accuracy of the headline.
Every participant performed these tasks 6 times: three times exposed to false headlines, three times exposed to true headlines.
We found that young people are not necessarily worse than adults at telling true from false information \citep{pennycook2020fighting}.
However, what was unexpected in our findings is that \textcolor{custompink}{online search} \textcolor{customgreen}{did not help the participants debunk false news as much as it boosted their accuracy perception of true news}.
This research \textcolor{customgreen}{clearly contradicts libertarian approaches to social media harms positioning the user as responsible for protecting themselves} from misinformation by performing online fact-checking and cross-source comparisons.
Our research \textcolor{customgreen}{emphasizes instead the importance of system-level moderation for curbing misinformation spread}.

\subsubsection*{Dynamics of toxic behavior in the Covid-19 vaccination debate}
From studying individual user's behavior, I moved, in a second work, to studying \textcolor{custompink}{group behavior on social media}.
We investigated, leveraging \textcolor{customblue}{data and network analysis}, the toxic behavior in Twitter conversations around the Covid-19 vaccination campaign in Italy \citep{bouleimen2023dynamics}.
As expected, we identified two main communities: a pro-vaccination and an anti-vaccination one.
However, when studying the evolution of toxicity levels within these communities, we found that, unlike a widespread understanding stating that groups radicalize together over time, our findings suggest instead that \textcolor{customgreen}{it is less toxic users who leave the conversation when the toxicity reaches a certain level}, giving then the impression that the community gets more toxic while it rather becomes populated by mostly already toxic users.
This research, in addition to \textcolor{customgreen}{providing a different insight on toxic behavior online}, clearly shows that \textcolor{customgreen}{novel mitigation approaches are needed}.
What if, instead of blocking problematic users, we think about interventions which keep everybody in the conversation in the first place?

\begin{tcolorbox}[colback=green!8, colframe=green!25, boxrule=0.5pt, arc=3pt]
    \subsection{Goal 2: Validating LLMs for social media simulations.}
    \label{sec:goal_2}
\end{tcolorbox}

\subsubsection*{The Collective Turing Test: Large Language Models Can Generate Realistic Multi-User Discussions.}
In a first paper addressing Goal 2 \citep{bouleimen2026collective}, I investigated the extent to which LLMs produced \textcolor{custompink}{group conversations} that resemble human ones.
We designed a \textcolor{customblue}{Turing Test} where participants were shown two side-by-side Reddit conversations (comments and replies to a post) and were asked to indicate which one they deemed authentically coming from human interactions.
We found that participants had difficulties telling the artificial from the original conversation, especially when confronted with conversations generated by \texttt{Llama 3 70B}.
Given the AI conversations being hardly distinguishable from human conversations in the eyes of human participants, we concluded that there exists an LLM (in our case \texttt{Llama 3 70B}) which, \textcolor{customgreen}{in the context of social media simulations, can produce reliable approximations of human conversations}, hence \textcolor{customgreen}{validating the usage of LLMs to simulate group conversations on social media}.

\subsubsection*{Illusory Truth or Mere Exposure? Model-Dependent Repetition Effects in LLM-Based Social Media Simulations.}
In \citet{bouleimen2026illusory}, we focused rather on validating one of the \textcolor{custompink}{cognitive biases} present in humans: the Illusory Truth Effect.
The ITE states that repeated claims are perceived to be more accurate than non-repeated claims.
%It is an established bias in human first shown in an experiment from 1977 \citep{hasher1977frequency} and consequently replicated by an abundant literature.
It is of particular interest in simulations for designing intervention policies, as it has been shown that it increases misinformation adoption and sharing intention on social media \citep{udry2024illusory}.
It is then important to investigate the manifestations of the ITE in the context of social media simulations.
To do so, we run a \textcolor{customblue}{simulation} in which we prompt an LLM to be a social media user tasked with interacting (resharing, commenting or doing nothing) with a news feed.
In this feed, one tweet will appear several times while all the other tweets will appear only once.
After this news feed interaction phase, we task the LLM, while keeping the same context window, to rate the truth value of 4 claims.
One of the claims corresponds to the tweet repeated in the news feed, while the three other claims are completely new to the LLMs and have never appeared in the simulation so far.
Our study highlighted considerable differences in the manifestation of the ITE across the four LLMs we conducted the experiment on.
For instance, \texttt{GPT-5-nano} did not show any effect, while \texttt{Gemma-3-4b-it} showed a significant increase in truth ratings of claims when repeated compared to when they are not.
However, for all four models studied in our paper, the repetition treatment only explained a small percentage of the variance of the ratings, while around half of the variance was attributed to the specific claims being rated as well as the news feeds presented to the model before the rating part.
Our study \textcolor{customgreen}{brings mixed indications on the presence or absence of ITE in LLMs in social media simulations.
Its manifestations are not systematic in social media simulations.}
\textcolor{customgreen}{Conclusions from simulating misinformation spread need to consider this limitation impacting current LLMs.}

\subsection*{Additional work}
\textit{During my PhD I conducted additional work, not included in this thesis.
It is briefly described in this section.}

I contributed to two projects related to studying users' search behavior in general \citep{hermida2025predicting,botturi2025exploring}.
In \citet{hermida2025predicting}, I contributed specifically to the analysis of the users' search queries.
In \citet{botturi2025exploring}, I contributed to the clustering analysis of the users' search behavior.\\

I contributed to the Social Computing Group's team project on auditing cultural bias in text-to-image systems \citep{urman2026prompt} where I helped with the data collection and analysis.\\
Additionally, my PhD proposal \citep{bouleimen2025using} was published in \textit{Companion Proceedings of the ACM Web Conference 2025} as part of the doctoral symposium.
Since then, most of the work of Goal 1 was kept, while I adapted Goal 2 to take into consideration the research updates in the field.
In fact, I was initially planning to build a generative ABM for simulating social media and intervention policies.
Meanwhile, the field evolved and a number of similar tools were already available in the literature.
The validation aspect, instead, was still missing.

\section{Conclusion}

% summarize the contributions
Motivated by the harms observed on online platforms and their serious consequences for individuals and society, this thesis contributes to the broader effort to mitigate these harms.
It addresses two main aspects of the problem: understanding user behavior online \textbf{(Goal 1)} and validating LLMs for social media simulations as a tool for designing intervention policies \textbf{(Goal 2)}.\\
Regarding the first aspect \textbf{(Goal 1)}, this thesis first provides new insights into how young people handle true and false narratives online: online search is less effective for refuting false narratives than for confirming true ones.
This finding underscores the importance of top-down, platform-level interventions.
Second, it examines the dynamics of toxic behavior on social media around specific events.
Contrary to the widespread belief that users radicalize over time, the results show that less toxic users eventually leave the conversation, creating the false impression that the overall toxicity of the community is increasing.
This finding calls for a more inclusive paradigm for designing intervention policies, one that focuses on keeping all users in the conversation in the first place.\\
Regarding the second aspect \textbf{(Goal 2)}, the validation of generative social media simulations, this thesis makes two contributions.
First, it shows that LLMs can be used to simulate collective conversations on social media.
Second, it shows that the Illusory Truth Effect, a cognitive bias observed in humans and linked to misinformation adoption, is not systematically reproduced in generative social media simulations, which currently makes such systems unreliable for modeling the spread and adoption of misinformation in a testing environment.

%limitations of the thesis

Overall, this thesis contributes to the development of more effective intervention policies for social media, with the aim of fostering a healthier and safer online environment for all while safeguarding societal well-being.

\subsection*{Recent Developments in the Social Media Landscape}
The social media landscape has changed substantially over the course of this thesis.
At the time of writing, in May 2026, algorithmic social media are considerably more widespread than when this thesis began in February 2022.
Scholars have described this shift as the decline of ``social'' media and the normalization of ``algorithmic'' media \citep{gerbaudo2026tiktok,nowacki2024old}.
Users of platforms such as TikTok or Instagram are no longer primarily exposed to content posted by their ``friends'', to borrow Facebook's now dated terminology, but rather to highly personalized and curated feeds that largely consist of recommendations from accounts they do not follow.
Artificial Intelligence (AI) has further transformed the field; like previous technological breakthroughs, it holds both considerable promise and considerable risk for society \citep{titus2023promise,ueno2023artificial,vaseashta2025dual}, including for social media.
AI has, for instance, enabled the production of misinformation at an unprecedented scale \citep{vinay2025emotional,park2025generative,zhou2023synthetic}, while also strengthening automated content moderation through the capabilities of LLMs \citep{huang2025content,chou2026open}.
These developments imply an evolution both in the nature of online harms and in the challenges of mitigating them.

At the same time, given the many simple and apparently effective interventions studied by independent researchers (see Sec.~\ref{sec:interventions_research}), one may ask why these interventions have not been implemented by social media platforms.
A central reason lies in the economic incentives of the private companies that operate these platforms \citep{bhargava2021ethics,germano2026ranking}.
Because the business model of these companies relies heavily on targeted advertising, platforms seek to maximize the time users spend on them, both to collect behavioral data and to retain users' attention, thereby increasing the audience available to advertisers.
Toxic, controversial, and sensational content, combined with addictive design choices, forms the core of attention engineering \citep{germano2026ranking}, an effective strategy for retaining users on the platform and keeping them ``engaged'' \citep{zuboff2019surveillance}.
In this context, several legislators have sought to regulate social media, for example through the Digital Services Act in the European Union, the Online Safety Amendment Act in Australia, and the Online Safety Act in the United Kingdom.
The impact of these efforts remains limited, however, particularly as current political signals in the United States, to whose legal system most of these companies are accountable, point away from regulation.

\subsection*{Towards Social Media as a Public Utility}
In light of these constraints, I argue for a more radical approach: providing social media as a public utility \citep{mueller2026governing}.
This approach is analogous to publicly funded journalism.
Public funding of journalism arose from the recognition that free and independent journalism is essential to a healthy democracy and society.
The same reasoning, I argue, applies to social media, given the extensive evidence that these platforms can undermine democratic processes \cite{bastos2019brexit,badawy2018analyzing,ferrara2017disinformation}.
Establishing social media as an independent, publicly funded institution, financed through taxation, would remove commercial incentives from the equation.
Technologies such as ActivityPub\footnote{\href{https://www.w3.org/TR/activitypub/}{https://www.w3.org/TR/activitypub/}} \citep{prodromou2024activitypub}, architectures such as server federation \citep{raman2019challenges,jeong2025navigating}, and protocols such as the Authenticated Transfer Protocol \citep{kleppmann2024bluesky} provide promising technical foundations on which independent, non-commercial social media could be built at the national, continental, or global level.
Whether such a model can be economically sustainable remains an open question \citep{ciriello2026decentralized}.
Nevertheless, this topic warrants further research and opens space for technological, legal, and economic innovation.

\subsection*{Outlook}
Beyond social media moderation, AI is emerging as a technology with the potential to transform society in ways comparable to, or even more disruptive than, the Industrial Revolution \citep{steinmetz2025progress,whitehouse2026ai}.
Profound changes are anticipated in the social \citep{baronchelli2024shaping}, political \citep{chehoudi2025artificial,hackenburg2025levers}, and economic \cite{cazzaniga2024gen} order of society, as well as at the emotional and potentially cognitive level of the individual \citep{riley2025human,santiago2025artificial,belli2025emotions}.
Society may thus be moving towards a new culture \citep{huemmer2025exploring}. \\
As a computational social scientist, I regard the study of these changes as both a compelling opportunity and a source of concern.
Romantic relationships, for instance, are likely to change with the emergence of AI companions \citep{sun2026ai,ho2025potential}.
Questions of cultural hegemony and representation \citep{tao2024cultural}, already studied in relation to the internet and data imbalances, are likely to take on a new dimension as people increasingly rely on AI to generate images, videos, or entire films depicting settings in low-resource languages and cultures.
Agentic AI is likely to transform the way we work, while at the same time posing serious security and agency risks \citep{chhabra2026agentic,chan2024visibility}.
Finally, AI-to-AI interaction is likely to soon become an established field of study.
In a world where individuals rely on their own AI assistants or sub-agents, AI-to-AI interactions will likely form the first links in the chain of interactions among humans and institutions \citep{fernandez2022delegation,borghoff2025human}.

This thesis has examined the promises and pitfalls of social media for society.
The next step is likely to concern AI and its promises and perils for society.

\section{Note on funding scheme}
My PhD was funded by more than one funding entity.
First, by the Swiss National Science Foundation (SNSF) through two different projects.
For 1 year and a half, I was funded through the LOIS project\footnote{\href{https://loisresearch.org/about/}{https://loisresearch.org/about/}}.
It is a cooperation between the Department of Innovative Technologies (DTI) and the Department of Education and Learning at the University of Applied Sciences and Arts of Southern Switzerland (SUPSI) from one side, and the Schwyz University of Teacher Education from the other.
The project is about studying young people's media literacy.
The DTI contribution, to which I belonged, was focusing on the experiment implementation and the data analysis.
For the 2 and a half following years, I was still funded by SNSF but instead through the CARISMA\footnote{\href{https://carisma-project.org/}{https://carisma-project.org/}} project, a collaboration between the DTI at SUPSI, the Department of Communication and Media Research at the University of Zurich and the Observatory of Social Media from Northeastern University.
It is a project about building simulations for designing social media intervention policies.
SUPSI's responsibilities consisted, at the time of the grant's acceptance, in collecting and analyzing social media data.
Afterwards, for the last year of my PhD, my work has been supported by the Social Computing Group as well as the GRC Career grant from the Graduate Campus of the University of Zurich.

\bibliographystyle{plainnat}
\bibliography{bibliography}

\chapter{Online search is more likely to lead youth to validate true news than to refute false ones}
\label{paper_1}
This paper is published as:
\begin{quote}
\bibentry{bouleimen2024online}
\end{quote}

\noindent
This project has been designed by Luca Luceri and Silvia Giordano. It started one and a half year before I joined the team. Felipe Cardoso developed the experiment's software and collected the data for the study. I took over the lead from Felipe Cardoso and, with the guidance of Luca Luceri, Luca Botturi, and Silvia Giordano, I conducted the analysis of the project and I drafted the paper. All authors reviewed the manuscript.

\includepdf[pages=-]{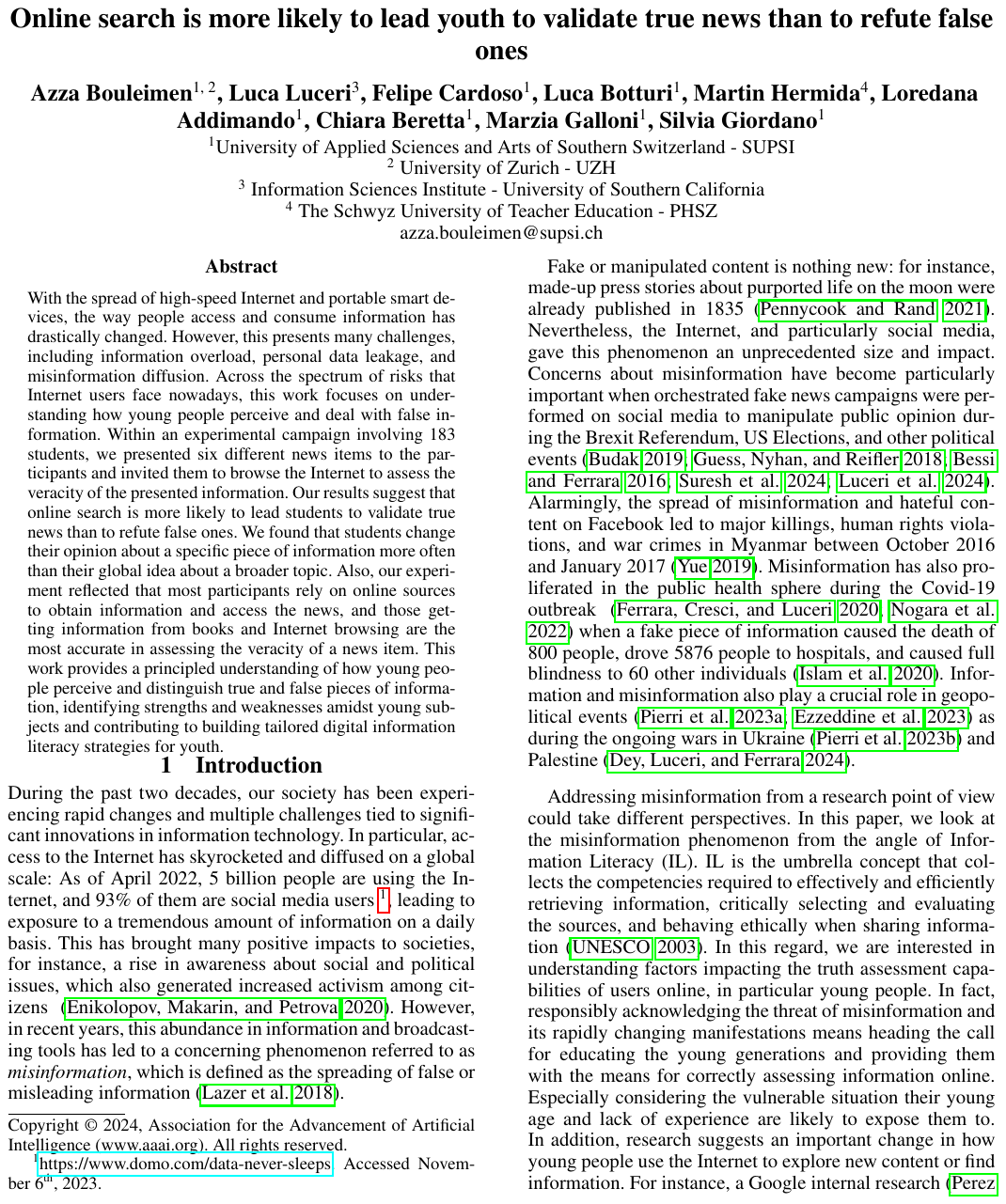}

\chapter{Dynamics of toxic behavior in the Covid-19 vaccination debate}
\label{paper_2}
This paper is published as:

\begin{quote}
\bibentry{bouleimen2023dynamics}
\end{quote}

\noindent
Following the idea from Silvia Giordano and Stefano Cresci, I designed the project and ran the analysis. Nicolò Pagan and Aleksandra Urman advised me while I conducted the project. I drafted the manuscript. All authors reviewed it.

\includepdf[pages=-]{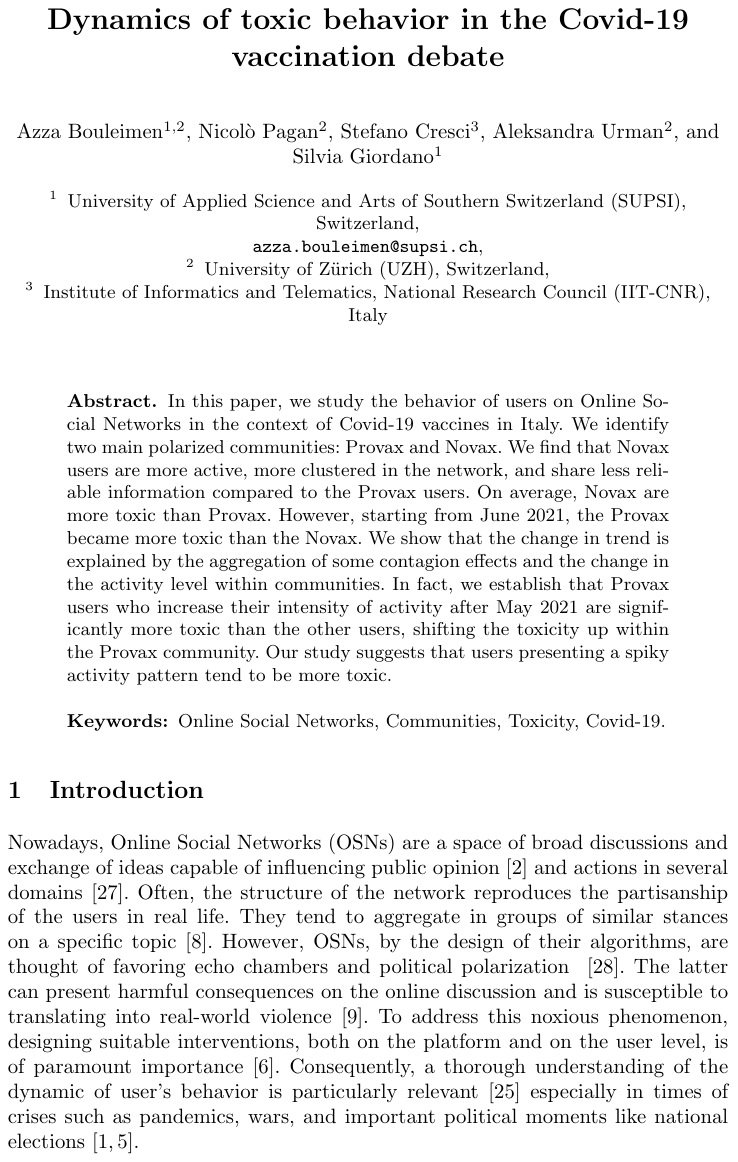}

\chapter{The Collective Turing Test: Large Language Models Can Generate Realistic Multi-User Discussions.}
\label{paper_3}
This paper is published as:

\begin{quote}
\bibentry{bouleimen2026collective}
\end{quote}

\noindent
I developed the experiment platform, collected data, conducted statistical analysis, conducted qualitative analysis and drafted the manuscript. Giordano De Marzo produced experiment stimuli with AI simulations. Taehee Kim contributed to research design and developed the statistical analysis framework. Nicolò Pagan conducted qualitative analysis. Hannah Metzler contributed to research design. David Garcia designed research and statistical analysis and supervised the project. All authors reviewed the manuscript.

\includepdf[pages=-]{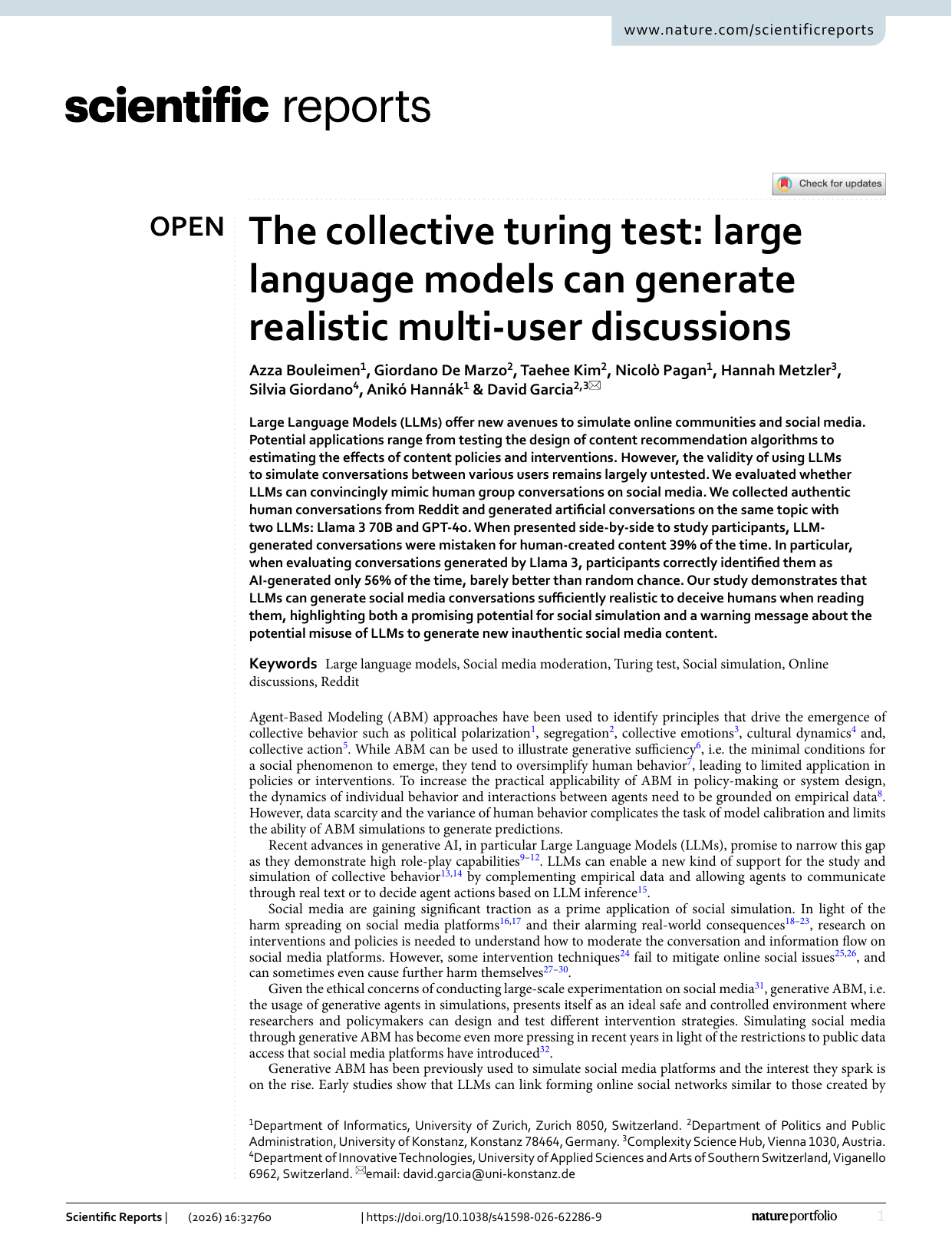}

\chapter{Illusory Truth or Mere Exposure? Model-Dependent Repetition Effects in LLM-Based Social Media Simulations}
\label{paper_4}
This paper is currently under review at COLM 2026:

\begin{quote}
\bibentry{bouleimen2026illusory}
\end{quote}

\noindent
I designed and conducted the project with the advise and supervision of Nicolò Pagan and Anikó Hannák. I drafted the paper, Nicolò Pagan edited it. All authors reviewed the manuscript.

\includepdf[pages=-]{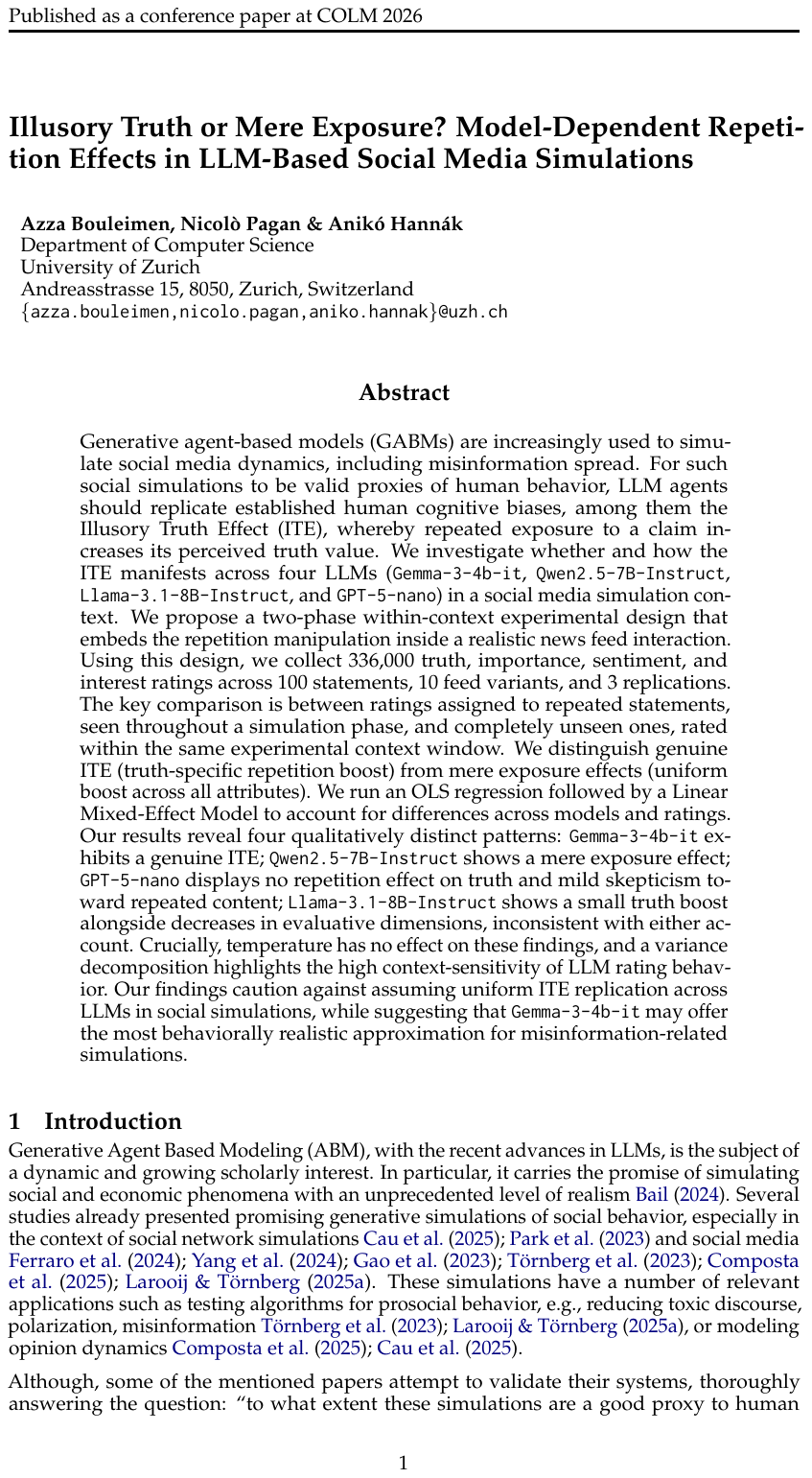}

\chapter*{Curriculum Vitae}
\addcontentsline{toc}{chapter}{Curriculum Vitae}

\newcommand{\cvsection}[1]{%
  \vspace{1em}\noindent{\large\bfseries #1}\par\vspace{0.3em}\hrule\vspace{0.5em}%
}
\newcommand{\cvinstitution}[1]{ & \textbf{#1}\\}

\cvsection{Personal details}
\noindent\begin{tabular}{@{}p{4cm}p{\dimexpr\linewidth-4cm-2\tabcolsep\relax}@{}}
First name & Azza \\[4pt]
Family name & Bouleimen \\[4pt]
Date of birth & April 7th, 1997 \\[4pt]
Place of birth & Tunis, Tunisia \\[4pt]
\end{tabular}

\cvsection{Education}
\noindent\begin{tabular}{@{}p{4cm}p{\dimexpr\linewidth-4cm-2\tabcolsep\relax}@{}}
\cvinstitution{University of Zurich}
Feb. 2022 -- Sep. 2026 & Doctoral program at the University of Zurich, Department of Informatics, Social Computing Group \\[4pt]
\cvinstitution{University of Carthage - SUP'COM}
Sep. 2017 -- Sep. 2020 & Engineering Degree in Telecommunications \\[4pt]
\cvinstitution{University of Tunis - IPEIT}
Sep. 2015 -- Jul. 2017 & First Cycle in Mathematics and Physics \\[4pt]
\end{tabular}

\cvsection{Professional Experience}
\noindent\begin{tabular}{@{}p{4cm}p{\dimexpr\linewidth-4cm-2\tabcolsep\relax}@{}}
\cvinstitution{University of Applied Sciences and Arts of Southern Switzerland}
May 2021 -- Apr. 2025 & Research Assistant at ISIN \\[4pt]
\cvinstitution{FNZ Switzerland SA (\textit{previously New Access})}
Nov. 2020 -- Apr. 2021 & Software Engineer \\[4pt]
\cvinstitution{Expensya}
Jul. -- Aug. 2019 & Software Engineer Intern \\[4pt]
\end{tabular}

\end{document}